\documentclass[a4paper,english,numberwithinsect]{no_linecount}

\usepackage{amsthm}
\usepackage{thmtools}

\newcommand{\bigO}{\mathcal{O}}

\newcommand{\ColGraph}[1]{\ensuremath{G_{#1}}\xspace}
\newcommand{\ColSet}[1]{\ensuremath{C_{#1}}\xspace}
\newcommand{\ColStack}{\ensuremath{S}\xspace}
\newcommand{\flipSeq}{\ensuremath{\sigma }\xspace}
\newcommand{\pointset}{\ensuremath{\mathcal{P}}\xspace}
\newcommand{\triang}[1]{\ensuremath{T_{\mathrm{#1}}}\xspace}

\theoremstyle{plain}
\newtheorem{problem}[theorem]{Problem}

\graphicspath{{./figures/}}
\DeclareGraphicsExtensions{.jpg,.JPG,.jpeg,.pdf,.PDF,.JPEG,.png,.PNG}
\usepackage{amsfonts}
\usepackage{mathtools}
\usepackage{thmtools,amsthm}
\usepackage[capitalize,noabbrev]{cleveref}
\usepackage{enumerate}
\usepackage{nicefrac}
\usepackage{complexity}
\usepackage{xspace}
\usepackage[ruled]{algorithm}
\usepackage{algpseudocode}
\usepackage{siunitx}

\crefname{conj}{Conjecture}{Conjectures}
\crefname{remark}{Remark}{Remarks}
\crefname{claim}{Claim}{Claims}
\crefname{problem}{Problem}{Problems}

\let\xPTAS\PTAS
\renewcommand{\PTAS}{\xPTAS\xspace}
\let\xFPT\FPT
\renewcommand{\FPT}{\xFPT\xspace}
\let\xNP\NP
\renewcommand{\NP}{\xNP\xspace}
\let\xPSPACE\PSPACE
\renewcommand{\PSPACE}{\xPSPACE\xspace}
\let\xXP\XP
\renewcommand{\XP}{\xXP\xspace}
\let\xFPTAS\FPTAS
\renewcommand{\FPTAS}{\xFPTAS\xspace}

\newcommand{\mail}[1]{\href{mailto:#1}{\url{#1}}}%
\newcommand{\destroytheorem}[1]{
    \makeatletter
    \expandafter\let\csname #1\endcsname\undefined
    \expandafter\let\csname end#1\endcsname\undefined
    \expandafter\let\csname c@end#1\endcsname\undefined
    \expandafter\let\csname c@#1\endcsname\undefined
    \makeatother
}
\destroytheorem{theorem}
\destroytheorem{lemma}
\destroytheorem{corollary}
\destroytheorem{conj}
\destroytheorem{obs}
\destroytheorem{definition}
\destroytheorem{example}
\destroytheorem{remark}
\destroytheorem{proposition}
\theoremstyle{plain}
\newtheorem{theorem}{Theorem}[section]
\newtheorem{lemma}[theorem]{Lemma}

\theoremstyle{definition}

\theoremstyle{remark}

\newtheoremstyle{claimstyle}{\topsep}{\topsep}{}{0pt}{\sffamily}{. }{5pt plus 1pt minus 1pt}%
{$\vartriangleright$ \thmname{#1}\thmnumber{ #2}\thmnote{ (#3)}}
\theoremstyle{claimstyle}

\title{Simpler and Faster Fixed-Parameter Tractability for the Triangulation Flip Distance}
\titlerunning{Fixed-Parameter Tractability for the Triangulation Flip Distance}

\author[1]{Oswin Aichholzer}
\author[1]{Joseph Dorfer}
\author[1]{Kai Kobbe}

\affil[1]{Graz University of Technology\\
  \texttt{\{%
    \href{mailto:oswin.aichholzer@tugraz.at}{oswin.aichholzer},%
    \href{mailto:joseph.dorfer@tugraz.at}{joseph.dorfer},%
    \href{mailto:kai.kobbe@tugraz.at}{kai.kobbe}%
  \}@tugraz.at}}

\authorrunning{O.~Aichholzer, J.~Dorfer, and K.~Kobbe}

\begin{document}
    \maketitle

    \begin{abstract}
        In a triangulation, a \emph{flip} replaces one edge with another so that the result is again a triangulation.
        We consider the problem of deciding whether two triangulations on a point set in general position can be transformed into one another by a sequence of at most~$k \in \mathbb{N}_0$ flips.

        This problem is \NP-complete but known to be fixed-parameter tractable when parameterized by the distance bound~$k$.
        The first such algorithm had runtime $\bigO^*(2^k \cdot 14^{11k})$, and a subsequent algorithm reduced the runtime to~$\bigO^*(32^k)$.\footnote{The $\bigO^*$-notation suppresses factors that are polynomial in the input size.}
        Both approaches rely on a detailed analysis of a dependency graph that captures precedence relations between flips.

        We give an algorithm with improved runtime $\bigO^*(16^k)$, based on a more direct argument showing how flips can be reordered without the need to analyze the dependency graph.
        A particular strength of our algorithm is its simplicity, which also makes it straightforward to implement.
    \end{abstract}

\section{Introduction}
\label{sec:introduction}

\begin{figure}[htb]
    \centering
    \includegraphics[scale=1]{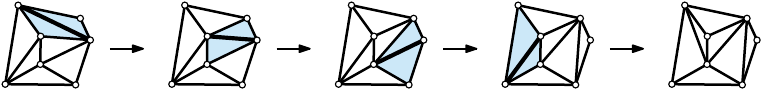}%
    \caption{
        A sequence of four flips between triangulations, where flipped edges are shown in bold.}
    \label{fig:intro_sequence}
\end{figure}

Triangulations are a fundamental tool in both theory and practice, with applications in computer graphics, computational geometry, robotics, and other fields.
We study the reconfiguration of triangulations through local operations called \emph{flips}.
More precisely, a flip removes one edge from a triangulation and inserts another, resulting in a new triangulation.
See \Cref{fig:intro_sequence} for an example of a flip sequence transforming an initial triangulation into a target triangulation.
Such modifications can, for example, improve mesh quality or support morphing between shapes.
Because each flip changes only a small part of the triangulation, it allows the structure to be adapted without reconstructing it from scratch.

We are particularly interested in short flip sequences that transform one triangulation into another.
Formally, we consider the following problem.

\begin{problem}\label{prob:point_set_variant}
    \textsc{Triangulation Flip Distance}.\\
    \descriptionlabel{Input:} Triangulations~$\triang{I}$ and~$\triang{F}$ on a general position point set and a distance bound $k\in\mathbb{N}_0$.
    \\
    \descriptionlabel{Question:} Does there exist a flip sequence from~$\triang{I}$ to~$\triang{F}$ of length at most~$k$?
\end{problem}

The terms used in the problem statement are defined more precisely in \Cref{subsec:basic_concepts}.

In general, the problem is known to be \NP-complete~\cite{aichholzer_2015_polygons,dorfer_2026_convex,lubiw_2015_npcomplete}, making a polynomial-time algorithm unlikely.
When the initial and target triangulations differ only slightly, one may hope to find a short flip sequence between them more efficiently.
Motivated by this, we present a fixed-parameter tractable algorithm whose runtime depends exponentially on the distance bound~$k$ and polynomially on the size of the triangulations.

\begin{restatable}{theorem}{FptFlips}
    \label{thrm:fpt_flips}
    \textsc{Triangulation Flip Distance} with distance bound~$k$ can be solved in time $\mathcal{O}^*(16^k)$.
    Hence, the problem is fixed-parameter tractable when parameterizing by~$k$.
\end{restatable}

The algorithm can be implemented using polynomial space, and a witnessing flip sequence can be recovered directly from it.
The problem was already known to be fixed-parameter tractable, as first established by Kanj, Sedgwick, and Xia~\cite{kanj_2017_fpt}, who gave an algorithm with runtime $\bigO^*(2^k \cdot 14^{11k})$.
Subsequently, Feng, Li, Meng, and Wang~\cite{feng_2021_fpt} improved the runtime to~$\bigO^*(32^k)$.
Both algorithms rely on a technical analysis of a dependency graph that captures precedence relations between flips.
The~$\bigO^*(32^k)$ algorithm repeatedly selects an edge of the current triangulation that is absent from the target triangulation and searches for a sequence of flips ending with a flip of that edge.
It enumerates all possibilities for how the~$k$ allowed flips are distributed among these sequences.
Our algorithm avoids this enumeration, allowing us to improve the runtime bound by a factor of roughly~$2^k$.

In addition to improving the runtime bound, our algorithm relies on only two properties that are easy to verify and from which the algorithm follows directly.
These techniques were developed while studying a fixed-parameter tractable algorithm for reconfiguring plane spanning trees using a restricted flip operation called an \emph{edge slide}~\cite{aichholzer_2026_slides}.
Several of our proofs and a good fraction of our notation are analogous to those in that work.

\subsection{Basic concepts}
\label{subsec:basic_concepts}

Before discussing the algorithm, we introduce basic concepts related to triangulations, flips between them, and parameterized complexity that will be useful throughout this manuscript.

\subparagraph{Triangulations.}
Let~$\pointset$ be a planar set of $n \geq 3$ points in general position, that is, no three points are collinear.
A \emph{triangulation} of~$\pointset$ is a set of non-crossing edges $T \subseteq \binom{\pointset}{2}$ that partition the convex hull~$\operatorname{conv}(\pointset)$ into triangles, with all points of~$\pointset$ used as triangle vertices.
Equivalently, a triangulation is an inclusion-maximal set of non-crossing segments with endpoints in~$\pointset$.
If~$h$ is the number of vertices on the boundary of $\operatorname{conv}(\pointset)$, then every triangulation has exactly $3n-h-3$ edges and $2n-h-2$ triangles.

The number of distinct triangulations depends on the exact point set but is always exponential in the number of points~\cite{aichholzer_2016_number_triangulations}.
If~$\pointset$ is in convex position, then it has exactly $C_{n-2}$ triangulations, where $C_i \in \bigO(4^i)$ denotes the $i$-th Catalan number.
As a universal upper bound, any set of~$n$ points in general position has at most $30^n$ triangulations~\cite{sharir_2011_counting}.

\subparagraph{Flips between triangulations.}
For a triangulation~$T$, a \emph{flip} is an operation that removes an edge $e \in T$ and adds an edge $f \notin T$ such that $T-e+f$ is again a triangulation of the same point set.
An edge can be flipped if and only if it is an interior edge whose two incident triangles form a convex quadrilateral, in which case $f$ is uniquely determined as the other diagonal; see again \Cref{fig:intro_sequence}.
    
The \emph{flip graph} of a point set~$\pointset$ captures the relationships between its triangulations under flips.
More specifically, it has one vertex for each triangulation of~$\pointset$ and an edge between two triangulations if one can be obtained from the other by a single flip.
The flip graph is connected for every point set in general position.
For point sets in convex position, it coincides with the graph of the associahedron.
By the above bounds on the number of triangulations, the flip graph has exponentially many vertices, making it impractical in general to store it explicitly or to apply standard graph algorithms that explore a large fraction of its vertices.

Given two triangulations~$\triang{I}$ and~$\triang{F}$ of the same point set, a \emph{flip sequence} from~$\triang{I}$ to~$\triang{F}$ corresponds to a path in the flip graph, represented by a sequence of triangulations~${\triang{I}=T_0,T_1,\ldots,T_{\ell-1},T_\ell=\triang{F}}$ such that consecutive triangulations differ by exactly one flip.
The \emph{length} of a flip sequence is its number~$\ell$ of flips.
The \emph{flip distance} between~$\triang{I}$ and~$\triang{F}$ is the length of a shortest flip sequence connecting them.

\subparagraph{Parameterized complexity.}
In a parameterized problem, an instance is represented by a pair $(I,k)$, where~$I$ is the input of size~$n$ and~$k$ is a parameter capturing some aspect of the instance, such as the bound on the flip distance in our case.
We measure the runtime not only in terms of the input size~$n$, but also in terms of the parameter~$k$.
A problem is in~\XP\ if it can be solved in polynomial time for every fixed~$k$, with an exponent that may depend on~$k$.
\Cref{prob:point_set_variant} is clearly in \XP, since we can enumerate all flip sequences of length at most~$k$ in time $n^{\bigO(k)}$.
A stronger property is fixed-parameter tractability (\FPT), which requires an algorithm with runtime $f(k) \cdot n^c$ for some computable function~$f$ and a constant~$c$ independent of~$k$.
Thus, in a fixed-parameter tractable algorithm, increasing~$k$ does not increase the degree of the polynomial in~$n$.

A \emph{kernelization} is a polynomial-time algorithm that transforms an instance $(I,k)$ into an equivalent instance $(I',k')$ of the same problem.
The resulting instance, which is called a \emph{kernel}, must have an encoding size bounded by a computable function~$g(k)$, independent of the original input size~$n$.
Not every parameterized problem admits a kernelization, as a decidable problem admits one if and only if it is fixed-parameter tractable~\cite{cygan_2015_parameterized}.
However, fixed-parameter tractability does not guarantee a kernel of polynomial size in~$k$.

\subsection{Related work}

Triangulations are well-studied objects; see for example the book by De Loera, Rambau, and Santos~\cite{de_loera_2010_triangulations} for a comprehensive overview.
Here, we focus on previous work concerning the reconfiguration of triangulations.

For two triangulations on a planar set of~$n$ points in general position, there always exists a flip sequence of length $\bigO(n^2)$, which can be obtained using so-called Lawson flips~\cite{lawson_1972_triangulations}.
To this end, we transform both triangulations into the same Delaunay triangulation and concatenate the first sequence with the reverse of the second.
Hurtado, Noy, and Urrutia~\cite{hurtado_1999_flipping} showed that this bound is tight, as there exist pairs of triangulations for which every connecting flip sequence has length~$\Omega(n^2)$.
For points in convex position with~$n > 12$, there always exists a flip sequence of length at most $2n-10$ as shown by Sleator, Tarjan, and Thurston~\cite{sleator_1988_rotation}, and this bound is also tight, as shown by Pournin~\cite{pournin_2014_associahedra}.

Although flip sequences matching these worst-case bounds can be computed in polynomial time, deciding whether there exists a flip sequence of length at most~$k \in \mathbb{N}$ between two triangulations is \NP-complete for point sets in general position, as shown by Lubiw and Pathak~\cite{lubiw_2015_npcomplete}, and for simple polygons, as shown by Aichholzer, Mulzer, and Pilz~\cite{aichholzer_2015_polygons}.
More recently, Dorfer~\cite{dorfer_2026_convex} strengthened these hardness results by proving that the problem is \NP-complete even for point sets in convex position.
Complementarily, Pilz~\cite{pilz_2014_apxhard} showed that the minimization variant of the problem is \APX-hard for point sets in general position, implying that it likely admits no polynomial-time approximation scheme.

Unlike for point sets in general position~\cite{hurtado_1999_flipping}, triangulations of convex point sets always satisfy the well-known \emph{happy edge property}:
For any two triangulations, there exists a shortest flip sequence between them that never flips an edge contained in both triangulations~\cite{sleator_1988_rotation}.

Regarding parameterized algorithms, Kanj, Sedgwick, and Xia~\cite{kanj_2017_fpt} first established fixed-parameter tractability for point sets in general position with an algorithm running in time~$\bigO^*(2^k \cdot 14^{11k})$.
Feng, Li, Meng, and Wang~\cite{feng_2021_fpt} subsequently improved this bound to~$\bigO^*(32^k)$.
For point sets in convex position, stronger results are known, partly due to the aforementioned happy edge property.
Exploiting the equivalence between flip distance and rotation distance in binary trees, Cleary and St.~John~\cite{cleary_2009_fpt} established a kernel of linear size.
This size was subsequently improved by Lucas~\cite{lucas_2010_kernel} and by Bosch-Calvo and Kelk~\cite{boschcalvo_2023_kernel}, with the latter obtaining a kernel with at most $(1+\varepsilon)k+2$ vertices for any fixed $\varepsilon > 0$.
Moreover, Li and Xia~\cite{li_2025_convex} developed an algorithm for the convex case with runtime~$\bigO^*(3.82^k)$.

\section{Structural properties}
\label{sec:properties}

We now establish two structural properties of flip sequences that are easy to prove and directly lead to our fixed-parameter tractable algorithm.
Both rely on tracking the movement of individual edges throughout a flip sequence, often referred to as their \emph{traces}, using the edge colorings introduced below.
This notion has recently proved useful in several contexts of reconfiguration~\cite{aichholzer_2026_trace,eppstein_2010_happy}.
Our edge colorings, which serve only to track edges throughout a flip sequence, should not be confused with flips in edge-labeled triangulations~\cite{bose_2018_labeled}, where the initial and target edge labels are part of the input and a flip sequence must also transform the initial labeling into the target labeling.
A connecting flip sequence does not always exist in this setting.
However, the Orbit Theorem established by Lubiw, Masárová, and Wagner~\cite{lubiw_2019_orbit} states that such a sequence exists if and only if each label can individually be moved to its target edge, ignoring the other labels.

The subsequently introduced concepts are based on those in~\cite{aichholzer_2026_slides}.

\subsection{Edge colorings and color-adjacency graphs}
\label{subsec:fpt_prelims}

Consider two triangulations~$\triang{I}$ and~$\triang{F}$ on a point set in general position, each with~$m$ edges.
Let $\triang{I} = T_0, \dots, T_\ell = \triang{F}$ denote an arbitrary flip sequence consisting of~$\ell$ flips.

We assign a distinct \emph{color} from $\{1,\dots,m\}$ to each edge in~$T_0$.
During each flip, the color of the deleted edge is transferred to the inserted edge, while the colors of all other edges remain unchanged.

\begin{figure}[htb]
    \centering
    \includegraphics[page=2]{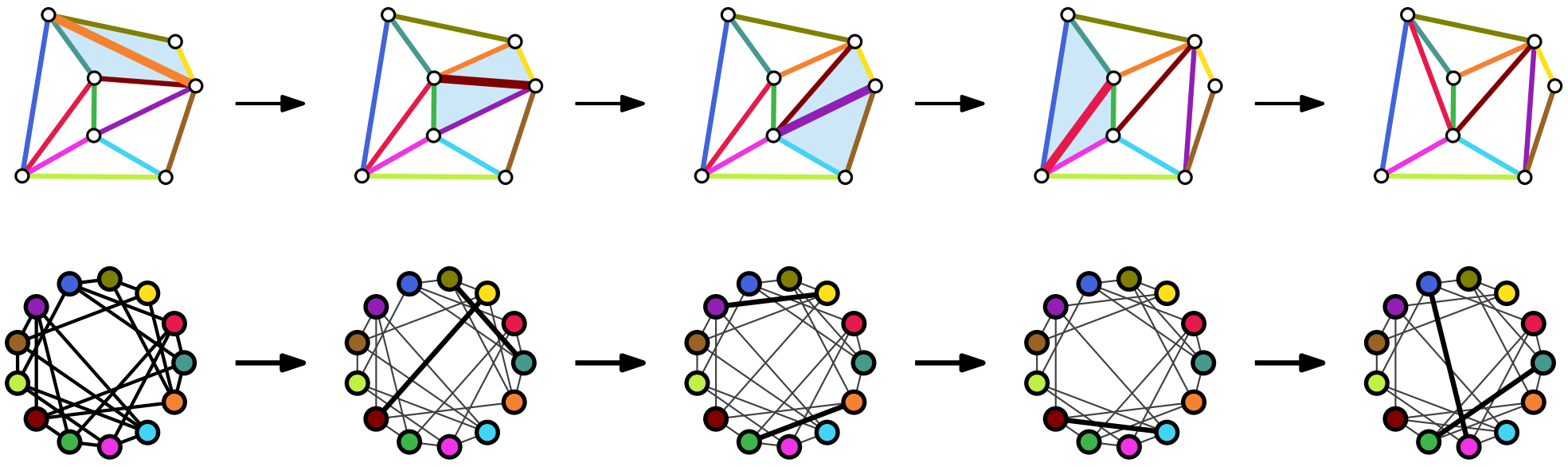}%
    \caption{
        A flip sequence illustrating the propagation of edge colors, together with the corresponding color-adjacency graph for each triangulation in the sequence.
        In each graph after the first, new adjacencies compared to the preceding graph are highlighted in black.}
        \label{fig:sequence_colored}
\end{figure}

We define a sequence $\ColGraph{0}, \dots, \ColGraph{\ell}$ of \emph{color-adjacency graphs} as follows.
Every graph in the sequence has the colors $\{1,\dots,m\}$ as vertices.
In~$\ColGraph{i}$, for $0 \leq i \leq \ell$, two distinct colors are adjacent if and only if their corresponding edges in~$T_i$ share an endpoint~$v$ and are consecutive in the cyclic order of edges incident to~$v$.
Since an edge has at most two cyclic neighbors at each of its endpoints, every vertex of~$\ColGraph{i}$ has degree at most four.
An example of a flip sequence with its corresponding color-adjacency graphs is shown in \Cref{fig:sequence_colored}.

Moreover, we denote by~$\ColSet{i}$ the set of colors that have been transferred in a flip of the prefix $T_0, \dots, T_i$.
Consequently, we have $|\ColSet{i}| \leq i$ since $\ColSet{0} = \emptyset$ and each flip adds at most one new color.

Whenever we consider a flip sequence $T_0, \dots, T_\ell$, we use~$\ColGraph{i}$ and~$\ColSet{i}$ for $0 \leq i \leq \ell$, as defined above with respect to an arbitrary but fixed coloring of the edges in~$T_0$ and the propagation of these colors along the sequence.
We identify the vertices of each color-adjacency graph with their corresponding colors, so that vertices of~$\ColGraph{i}$ and elements of~$\ColSet{i}$ are all regarded as colors assigned to the edges of the triangulation.

\subsection{Tracing color-adjacencies and reordering flip sequences}
\label{subsec:fpt_observations}
We are now ready to establish the first structural property.
Intuitively, it states that every adjacency between colors arising during a flip sequence can be traced back to the initial color-adjacency graph through colors transferred up to that point.
    
\begin{lemma}
\label{lem:adjacent_same_component}
    For a given flip sequence $T_0,\dots,T_\ell$ with $\ell \geq 0$, every adjacent pair of vertices in~$\ColGraph{\ell}$ is connected by a path in~$\ColGraph{0}$, with all inner vertices of the path in~$\ColSet{\ell}$.
\end{lemma}

\begin{figure}[htb]
    \centering
    \includegraphics[page=3]{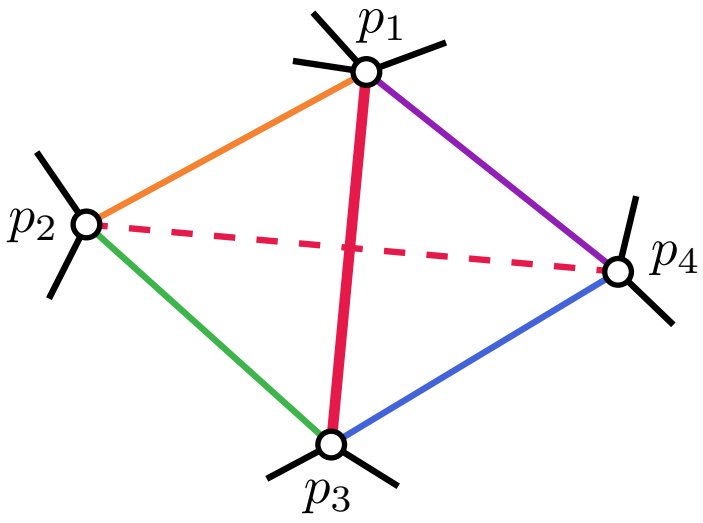}
    \caption{
        A flip in the quadrilateral $Q=(p_1,p_2,p_3,p_4)$ replaces the solid red edge by the dashed red edge.
        At~$p_1$ and~$p_3$, boundary-edge colors may become adjacent in the color-adjacency graph.}
    \label{fig:adjacent_same_component}
\end{figure}

\begin{proof}
    We prove the statement for every prefix $T_0,\dots,T_i$ by induction on~$i$.
    The case $i=0$ is immediate.
    Now let $1 \leq i \leq \ell$ and assume that the statement holds for $T_0,\dots,T_{i-1}$.
    We show that it also holds for $T_0,\dots,T_i$.
        
    Suppose that the $i$-th flip replaces the edge~$p_1p_3$ by the edge~$p_2p_4$ in the convex quadrilateral $Q := (p_1,p_2,p_3,p_4)$, transferring color~$c$.
    We examine where new adjacencies can arise in~$\ColGraph{i}$; see also \Cref{fig:adjacent_same_component}.
    No new adjacencies can arise at a point other than $p_1,\dots,p_4$.

    \begin{itemize}
        \item At each of~$p_2$ and~$p_4$, no new adjacencies can arise either.
        Indeed, the edge~$p_2p_4$ is inserted between the two boundary edges of~$Q$ incident to the point.
        However, its color~$c$ was already adjacent to the colors of these edges in~$\ColGraph{i-1}$.
        \item At each of~$p_1$ and~$p_3$, the edge~$p_1p_3$ is removed from the respective cyclic order, causing the two incident boundary edges of~$Q$, say~$e$ and~$e'$, to become consecutive.
        Thus, a new adjacency between the colors of~$e$ and~$e'$ may arise.
        However, by the induction hypothesis, there exists a path in~$\ColGraph{0}$ from the color of~$e$ to~$c$ and another from~$c$ to the color of~$e'$, both having all their inner vertices in~$\ColSet{i-1} \subseteq \ColSet{i}$.
        Combining these paths yields a path between the colors of~$e$ and~$e'$ in~$\ColGraph{0}$ whose inner vertices all belong to~$\ColSet{i}$, since the only additional inner vertex is~$c \in \ColSet{i}$.
    \end{itemize}

    Hence, every new adjacency in~$\ColGraph{i}$ admits a connecting path in~$\ColGraph{0}$ whose inner vertices belong to~$\ColSet{i}$.
    Since the same holds for all previously existing adjacencies by the induction hypothesis, the statement follows for the prefix $T_0,\dots,T_i$, completing the induction.
\end{proof}

Using the above insight, we now establish the key structural property underlying our fixed-parameter tractable algorithm.
Essentially, it shows how flips in a sequence can be reordered while preserving the validity of the sequence.
This allows us to restrict our search to a small number of possible flips at each step. 
The following lemma can be viewed as a condensed formulation of several important structural ideas that emerge from the analysis of Kanj, Sedgwick, and Xia~\cite{kanj_2017_fpt}.

\begin{lemma}
\label{lem:local_branching}
    For a given flip sequence $T_0,\dots,T_\ell$ with $\ell \geq 1$ and a given color $c \in \ColSet{\ell}$, at least one of the following two statements is true.
    \begin{enumerate}[(i)]
        \item \label{item:flip_color}
        The first flip transferring~$c$ can be moved to the first position of the flip sequence while preserving the relative order of all other flips and still ending at~$T_\ell$.
        \item \label{item:flip_neighbor}
        There is a different color $c' \in \ColSet{\ell}$ such that~$c'$ is one of the at most four neighbors of~$c$ in~$\ColGraph{0}$ and~$c'$ is transferred in a flip of the sequence strictly before the first flip transferring~$c$.
    \end{enumerate}
\end{lemma}

\begin{proof}
    Suppose that the $i$-th flip in the sequence is the first to transfer~$c$.
    Note that~$c$ is adjacent in~$\ColGraph{i-1}$ to all four colors $c_1, \dots, c_4$ of the edges in~$T_{i-1}$ bounding the convex quadrilateral~$Q$ in which the $i$-th flip is executed.
    Thus, by \Cref{lem:adjacent_same_component}, there exists a path from~$c$ to each of these four colors in~$\ColGraph{0}$, with inner vertices of the path corresponding to colors in~$\ColSet{i-1}$.
    By definition, every color in~$\ColSet{i-1}$ has been transferred strictly before the~$i$-th flip.
    Hence, if at least one of these four paths has an inner vertex, then the first vertex after~$c$ on that path is a neighbor of~$c$ in~$\ColGraph{0}$ whose color was transferred before the~$i$-th flip, establishing statement~(\ref{item:flip_neighbor}).

    For the remainder of the proof, assume that none of the four paths contains an inner vertex.
    Then~$c$ is already adjacent to all four colors $c_1,\dots,c_4$ in~$\ColGraph{0}$.
    If any of these colors has been transferred strictly before the $i$-th flip, then statement~(\ref{item:flip_neighbor}) holds immediately.

    Therefore, it remains to assume that none of the colors $c_1,\dots,c_4$ has been transferred before the $i$-th flip.
    This implies that every edge bounding~$Q$ was already present in~$T_0$ and has not been flipped before the $i$-th flip.
    Since the diagonal of~$Q$ also remains unchanged, the same flip is already possible in~$T_0$.
    Moreover, none of the preceding flips modifies the triangulation inside~$Q$, so moving this flip to the beginning preserves their validity.
    Hence, statement~(\ref{item:flip_color}) holds.
        
    Thus, at least one of the two statements holds in every case, completing the proof.
\end{proof}
    
\section{Fixed-parameter tractable algorithm}
\label{subsec:fpt_algo}

We present a fixed-parameter tractable algorithm to decide whether two triangulations~$\triang{I}$ and~$\triang{F}$ on a point set in general position are connected by a flip sequence of length at most~$k \geq 0$.
The number of edges in each triangulation is denoted by~$m$.

First, we handle a few simple cases.
If $\triang{I} = \triang{F}$, we answer \texttt{yes}.
Moreover, since the flip distance between two triangulations is bounded by the number of crossings between their edges~\cite{hanke_1996_edge_flipping}, which is at most~$m^2$, we also answer \texttt{yes} if $k \geq m^2$.
If $\triang{I} \neq \triang{F}$ and $k = 0$, we answer \texttt{no}.
Hence, throughout the remainder of the algorithm, we may assume that $\triang{I} \neq \triang{F}$ and $1 \leq k < m^2$; in particular, $k$ is polynomially bounded in~$m$.

Next, we arbitrarily assign distinct colors from $\{1,\dots,m\}$ to the edges of~$\triang{I}$ and fix this initial assignment throughout the algorithm.
Whenever an edge is flipped, its color is transferred to the inserted edge as described above.
The target triangulation~$\triang{F}$ remains uncolored, so all comparisons and operations involving it ignore edge colors.

A \emph{search state} is a triple $(T,i,\ColStack)$, where $i \in \{0,\dots,k-1\}$ and~$T \neq \triang{F}$ is an edge-colored triangulation that, including its coloring, is reachable from~$\triang{I}$ by at most~$i$ flips.
Here, $\ColStack$ is a nonempty stack of at most~$k$ distinct colors.
Intuitively, $\ColStack$ directs the search towards flip sequences starting from~$T$ with the following property:
for any two colors~$c$ and~$c'$ on~$\ColStack$, if~$c'$ lies above~$c$, then the first flip transferring~$c'$ occurs strictly before the first flip transferring~$c$.
We write~$|\ColStack|$ for the number of colors on~$\ColStack$, $\ColStack^-$ for the stack obtained by popping its topmost element, and~$\ColStack+c$ for the stack obtained by pushing a color~$c$ onto~$\ColStack$.

The initial search state is $(\triang{I},0,\ColStack_\mathrm{I})$, where~$\ColStack_\mathrm{I}$ contains a single color of an edge in~$\triang{I} \setminus \triang{F}$.
We will show that it suffices to choose one arbitrary such color and there is no need to create a separate initial state for every possible choice.

Next, we describe how to process a search state $(T,i,\ColStack)$.
If~$T$ and~$\triang{F}$ differ only in a single flip, we terminate the algorithm and return \texttt{yes}.
Else, we create two types of successor search states, namely at most one \emph{flip-state} and at most four \emph{stack-states}.
Both types are search states as defined above, with the terminology only distinguishing how they are obtained.
A state may have successors of both types.
In the following description of how these successors are constructed, we denote by~$c$ the topmost color on~$\ColStack$.

\begin{enumerate}[(i)]
    \item \descriptionlabel{Flip-state.}
    We create a flip-state only if $i \leq k-2$ and the edge of color~$c$ can be flipped in~$T$.
    In this case, let~$T'$ denote the triangulation obtained by executing this flip.
    Recall that~$T' \neq \triang{F}$, since otherwise the algorithm would already have returned~\texttt{yes} by the above check.
    We set $\ColStack'=\ColStack^-$ and, if $|\ColStack'|=0$, push the color of an arbitrary edge in~$T' \setminus \triang{F}$ onto~$\ColStack'$.
    It suffices to choose one such color without branching over the possible choices.
    Finally, we create the flip-state $(T',i+1,\ColStack')$.
    \item \descriptionlabel{Stack-states.}
    We create stack-states only if $i + |\ColStack| \leq k-1$.
    In this case, we consider the at most four colors adjacent to~$c$ in the color-adjacency graph of~$T$.
    For each such color~$c'$ that does not already occur in~$\ColStack$, we create the stack-state $(T,i,\ColStack+c')$.
    No flip is executed when creating these states.
\end{enumerate}

The search states constructed during the algorithm can be processed in any order, but to ensure that only polynomial space is necessary, we process them depth-first, storing only the states needed for backtracking.
Note that the same state may be constructed and thus processed multiple times.
If no search state remains to be processed, the algorithm terminates and returns \texttt{no}.

We now prove the correctness of the algorithm and analyze its runtime.

\FptFlips*

\begin{proof}
    We prove that the algorithm described above has the stated properties.
    First, we show that all steps are well-defined and can be executed.
    Afterwards, we prove the correctness of the algorithm and finally analyze its runtime.
    Let~$\triang{I}$ and~$\triang{F}$ denote the initial and final triangulations given as input to the algorithm.

    \medskip
    \descriptionlabel{Well-definedness.}
    Most operations of the algorithm are clearly executable.
    What remains to show is that the stack of every created search state is nonempty, so that its topmost color is always defined.
    Indeed, the stack of the initial state contains one color.
    When a flip-state is created, the topmost color is removed from the stack, but another color is pushed onto it if it is empty.
    When a stack-state is created, no color is removed from the stack, but another color is pushed onto it, so the resulting stack contains at least two colors.
    The required pushes at initialization and during the creation of a flip-state are always possible, since the respective triangulation differs from~$\triang{F}$; otherwise, the algorithm would have already terminated answering \texttt{yes}.

    \medskip
    \descriptionlabel{Correctness.}
    We show in the runtime analysis below that the algorithm always terminates and hence returns either \texttt{yes} or \texttt{no}.
    Here, we prove that it returns \texttt{yes} if and only if there exists a flip sequence between~$\triang{I}$ and~$\triang{F}$ of length at most~$k$.
    This is clear for the simple cases handled at the beginning, so we focus on the main part of the algorithm.

    \medskip
    \noindent
    \emph{The ``only if'' direction.}
    The algorithm returns \texttt{yes} precisely when processing a search state~$(T,i,\ColStack)$ for which~$\triang{F}$ is reachable from~$T$ by a single flip.
    By the maintained invariants of search states, we have~$i<k$ and~$T$ is reachable from~$\triang{I}$ within~$i$ flips.
    This certifies the existence of a flip sequence of length at most~$i+1\leq k$.

    To see that these invariants are preserved, note that creating a flip-state executes a valid flip and increments the counter by one.
    At no other point in the algorithm is a flip executed.
    Such a flip-state is created only when the current counter is at most~$k-2$, so the new counter is strictly smaller than~$k$. 

    \medskip
    \noindent
    \emph{The ``if'' direction.}
    Suppose that there exists a flip sequence of length at most~$k$ from~$\triang{I}$ to~$\triang{F}$.
    We call a search state~$(T,i,\ColStack)$ \emph{feasible} if there exists a flip sequence~$\flipSeq$ from~$T$ to~$\triang{F}$ of length at most~$k-i$ that transfers every color on~$\ColStack$ and respects the order prescribed by the stack.
    That is, whenever a color~$c'$ is above a color~$c$ on~$\ColStack$, the first flip in~$\flipSeq$ transferring~$c'$ occurs strictly before the first flip transferring~$c$.
    The initial state is feasible because its stack contains only the color of an edge in~$\triang{I} \setminus \triang{F}$, which must be transferred by the assumed sequence of length at most~$k$.

    We show that whenever the algorithm processes a feasible state, it either returns \texttt{yes} or creates at least one feasible successor state.
    To this end, consider the flip sequence~$\flipSeq$ witnessing the feasibility of~$(T,i,\ColStack)$ and denote by~$c$ the topmost color on~$\ColStack$.
    By applying \Cref{lem:local_branching} to the sequence~$\flipSeq$ with initial triangulation~$T$, either (i)~the first flip transferring~$c$ can be moved to the beginning of~$\flipSeq$ without changing the order of the remaining flips, or~(ii)~some color~$c'$ adjacent to~$c$ in the color-adjacency graph of~$T$ is transferred in a flip strictly before the first flip transferring~$c$.

    For case~(i), let~$T'$ be the triangulation obtained by flipping the edge of color~$c$ in~$T$.
    If~$T'=\triang{F}$, the algorithm returns \texttt{yes} at the initial check, before creating any successor states.
    Otherwise, moving the first flip transferring~$c$ to the beginning of~$\flipSeq$ and removing it yields a valid flip sequence from~$T'$ to~$\triang{F}$ of length at most~$k-i-1$.
    This sequence transfers every color on~$\ColStack^-$ and respects its precedence constraints.
    Since~$T'\neq\triang{F}$, the remaining sequence contains at least one flip, and hence~$i\leq k-2$, so the necessary condition for creating the flip-state is satisfied.
    Thus, if~$\ColStack^-$ is nonempty, $(T',i+1,\ColStack^-)$ is the created flip-state and is feasible.
    If~$\ColStack^-$ is empty, the algorithm additionally pushes the color of an edge in~$T' \setminus \triang{F}$ onto the stack.
    The same sequence witnesses feasibility in this case since that edge must be flipped at some point.

    For case~(ii), the first flip transferring~$c'$ strictly precedes the first flip transferring~$c$ and therefore also precedes the first flip transferring every other color on~$\ColStack$.
    Consequently, $c'$ is not already on~$\ColStack$, and~$\flipSeq$ witnesses the feasibility of $(T,i,\ColStack+c')$.
    Moreover, since the first transfers of all $|\ColStack|+1$ colors on~$\ColStack+c'$ occur in distinct flips of~$\flipSeq$, we have $|\ColStack|+1 \leq k-i \leq k$, and hence this stack-state is created.

    Thus, every feasible search state either produces a feasible successor or causes the algorithm to return \texttt{yes}.
    Since the initial state is feasible by assumption and the algorithm terminates, as shown below, it must eventually return \texttt{yes}.
        
    \medskip
    \noindent
    This completes the proof of correctness.
        
    \medskip
    \descriptionlabel{Runtime.}
    Again, the simple cases covered in the beginning clearly do not violate the claimed runtime bounds, so that we can focus on the main part of the algorithm.

    We begin by bounding the total number of search states processed by the algorithm.
    To account for the fact that the same search state may be constructed and processed multiple times, we treat individual occurrences as distinct search states.
    Thus, the algorithm explores a search tree in which each state is connected to the state from which it was created.
    For a given search state, we define its \emph{predecessor sequence} as the sequence of states along the unique path from the initial state to the given state in this search tree.
    Thus, the number of processed search states is at most the number of vertices in the search tree, which equals the number of predecessor sequences.

    Each predecessor sequence contains at most~$k-1$ flip-states and at most~$k$ stack-states after the initial state, and therefore consists of at most~$2k$ states.
    Indeed, each flip-state increases~$i$, which stays strictly below~$k$, while each stack-state increases~$i+|\ColStack|$, which is at most~$k$.
    Neither~$i$ nor~$i+|\ColStack|$ ever decreases when creating a successor state.
    Therefore, the number of possible interleavings of flip-states and stack-states in predecessor sequences of at most~$2k$ states is bounded by $\sum_{\ell=0}^{2k-1} 2^\ell \in \bigO(4^k)$.
    For any fixed interleaving, once the first~$\ell \geq 1$ search states are fixed, the $(\ell+1)$-th state is uniquely determined if it is a flip-state, while there are at most four choices if it is a stack-state.
    Consequently, each of the~$\bigO(4^k)$ interleavings corresponds to at most~$4^k$ predecessor sequences, yielding~$\bigO(16^k)$ predecessor sequences, and hence processed search states, in total.

    Each search state can be processed in time~$m^{\bigO(1)}$, where~$m$ is the number of edges in a triangulation.
    Indeed, only a constant number of described operations are performed, each taking~$m^{\bigO(1)}$ time, using the assumption that $k \in m^{\bigO(1)}$.
    This also includes maintaining a global stack of search states during the depth-first search.

    In summary, each iteration takes time $m^{\bigO(1)}$, and the total number of iterations is~$\bigO(16^k)$.
    This proves the claimed runtime bound of~$\bigO^*(16^k)$.
\end{proof}

\section{Conclusion}

We presented a simple and efficient fixed-parameter tractable algorithm for solving the well-studied \textsc{Triangulation Flip Distance} problem with runtime~$\bigO^*(16^k)$, improving upon the previously best known bound of~$\bigO^*(32^k)$.

As already asked by Kanj, Sedgwick, and Xia~\cite{kanj_2017_fpt} and Feng, Li, Meng, and Wang~\cite{feng_2021_fpt}, the question of whether the problem admits a kernel of size \emph{polynomial} in~$k$ for point sets in general position remains open.

Moreover, combining our color-stack approach with Eppstein's lower bound~\cite{eppstein_2010_happy}, in a similar spirit to its use by Mayer and Mutzel~\cite{mayer_2024_astar}, appears promising for obtaining practically efficient algorithms.

\newpage

    \bibliography{bibliography}

@article{lawson_1972_triangulations,
	title        = {Transforming triangulations},
	author       = {Charles L. Lawson},
	year         = 1972,
	journal      = {Discrete Mathematics},
	volume       = 3,
	number       = 4,
	pages        = {365--372},
	doi          = {10.1016/0012-365X(72)90093-3}
}

@article{hurtado_1999_flipping,
	title        = {Flipping edges in triangulations},
	author       = {Ferran Hurtado and Marc Noy and Jorge Urrutia},
	year         = 1999,
	journal      = {Discrete \& Computational Geometry},
	volume       = 22,
	number       = 3,
	pages        = {333--346},
	doi          = {10.1007/PL00009464}
}

@article{sleator_1988_rotation,
	title        = {Rotation distance, triangulations, and hyperbolic geometry},
	author       = {Daniel D. Sleator and Robert E. Tarjan and William P. Thurston},
	year         = 1988,
	journal      = {Journal of the American Mathematical Society},
	volume       = 1,
	number       = 3,
	pages        = {647--681},
	doi          = {10.1090/S0894-0347-1988-0928904-4}
}

@article{pournin_2014_associahedra,
	title        = {The diameter of associahedra},
	author       = {Lionel Pournin},
	year         = 2014,
	journal      = {Advances in Mathematics},
	volume       = 259,
	pages        = {13--42},
	doi          = {10.1016/j.aim.2014.02.035}
}

@article{lubiw_2015_npcomplete,
	title        = {Flip distance between two triangulations of a point set is {NP}-complete},
	author       = {Anna Lubiw and Vinayak Pathak},
	year         = 2015,
	journal      = {Computational Geometry},
	volume       = 49,
	pages        = {17--23},
	doi          = {10.1016/j.comgeo.2014.11.001}
}

@article{pilz_2014_apxhard,
	title        = {Flip distance between triangulations of a planar point set is {APX}-hard},
	author       = {Alexander Pilz},
	year         = 2014,
	journal      = {Computational Geometry},
	volume       = 47,
	number       = 5,
	pages        = {589--604},
	doi          = {10.1016/j.comgeo.2014.01.001}
}

@article{aichholzer_2015_polygons,
	title        = {Flip distance between triangulations of a simple polygon is {NP}-complete},
	author       = {Oswin Aichholzer and Wolfgang Mulzer and Alexander Pilz},
	year         = 2015,
	journal      = {Discrete \& Computational Geometry},
	volume       = 54,
	number       = 2,
	pages        = {368--389},
	doi          = {10.1007/s00454-015-9709-7}
}

@misc{dorfer_2026_convex,
	title        = {Flip Distance Between Triangulations of Convex Polygons is {NP}-Complete},
	author       = {Joseph Dorfer},
	year         = 2026,
	doi          = {10.48550/arXiv.2602.22874},
	note         = {Accepted to the Symposium on Foundations of Computer Science (FOCS)}
}

@article{cleary_2009_fpt,
	title        = {Rotation distance is fixed-parameter tractable},
	author       = {Sean Cleary and Katherine {St. John}},
	year         = 2009,
	journal      = {Information Processing Letters},
	volume       = 109,
	number       = 16,
	pages        = {918--922},
	doi          = {10.1016/j.ipl.2009.04.023}
}

@article{lucas_2010_kernel,
	title        = {An improved kernel size for rotation distance in binary trees},
	author       = {Joan M. Lucas},
	year         = 2010,
	journal      = {Information Processing Letters},
	volume       = 110,
	number       = {12--13},
	pages        = {481--484},
	doi          = {10.1016/j.ipl.2010.04.022}
}

@article{boschcalvo_2023_kernel,
	title        = {An improved kernel for the flip distance problem on simple convex polygons},
	author       = {Miguel Bosch-Calvo and Steven Kelk},
	year         = 2023,
	journal      = {Information Processing Letters},
	volume       = 182,
	pages        = 106381,
	doi          = {10.1016/j.ipl.2023.106381}
}

@article{li_2025_convex,
	title        = {An {$\mathcal{O}(3.82^k)$} time {FPT} algorithm for convex flip distance},
	author       = {Haohong Li and Ge Xia},
	year         = 2025,
	journal      = {Discrete \& Computational Geometry},
	volume       = 73,
	number       = 3,
	pages        = {702--718},
	doi          = {10.1007/s00454-023-00596-9}
}

@article{kanj_2017_fpt,
	title        = {Computing the flip distance between triangulations},
	author       = {Iyad Kanj and Eric Sedgwick and Ge Xia},
	year         = 2017,
	journal      = {Discrete \& Computational Geometry},
	volume       = 58,
	number       = 2,
	pages        = {313--344},
	doi          = {10.1007/s00454-017-9867-x}
}

@article{feng_2021_fpt,
	title        = {An improved {FPT} algorithm for the flip distance problem},
	author       = {Qilong Feng and Shaohua Li and Xiangzhong Meng and Jianxin Wang},
	year         = 2021,
	journal      = {Information and Computation},
	volume       = 281,
	pages        = 104708,
	doi          = {10.1016/j.ic.2021.104708}
}

@article{sharir_2011_counting,
	title        = {Counting Triangulations of Planar Point Sets},
	author       = {Micha Sharir and Adam Sheffer},
	year         = 2011,
	journal      = {The Electronic Journal of Combinatorics},
	volume       = 18,
	number       = 1,
	pages        = {P70},
	doi          = {10.37236/557}
}

@inproceedings{aichholzer_2016_number_triangulations,
	title        = {An Improved Lower Bound on the Minimum Number of Triangulations},
	author       = {Oswin Aichholzer and Victor Alvarez and Thomas Hackl and Alexander Pilz and Bettina Speckmann and Birgit Vogtenhuber},
	year         = 2016,
	booktitle    = {International Symposium on Computational Geometry (SoCG)},
	pages        = {7:1--7:16},
	doi          = {10.4230/LIPIcs.SoCG.2016.7}
}

@book{de_loera_2010_triangulations,
	title        = {Triangulations: Structures for Algorithms and Applications},
	author       = {Jes{\'u}s A. De Loera and J{\"o}rg Rambau and Francisco Santos},
	year         = 2010,
	publisher    = {Springer},
	series       = {Algorithms and Computation in Mathematics},
	volume       = 25,
	doi          = {10.1007/978-3-642-12971-1}
}

@article{hanke_1996_edge_flipping,
	title        = {The Edge-Flipping Distance of Triangulations},
	author       = {Sabine Hanke and Thomas Ottmann and Sven Schuierer},
	year         = 1996,
	journal      = {Journal of Universal Computer Science},
	volume       = 2,
	number       = 8,
	pages        = {570--579},
	doi          = {10.3217/jucs-002-08-0570}
}

@article{eppstein_2010_happy,
	title        = {Happy Endings for Flip Graphs},
	author       = {David Eppstein},
	year         = 2010,
	journal      = {Journal of Computational Geometry},
	volume       = 1,
	number       = 1,
	pages        = {3--28},
	doi          = {10.20382/jocg.v1i1a2}
}

@inproceedings{mayer_2024_astar,
	title        = {Engineering {A*} Search for the Flip Distance of Plane Triangulations},
	author       = {Philip Mayer and Petra Mutzel},
	year         = 2024,
	booktitle    = {International Symposium on Experimental Algorithms (SEA)},
	pages        = {23:1--23:20},
	doi          = {10.4230/LIPIcs.SEA.2024.23}
}

@inproceedings{aichholzer_2026_trace,
	title        = {Structural Properties of Shortest Flip Sequences Between Plane Spanning Trees},
	author       = {Oswin Aichholzer and Joseph Dorfer and Peter Kramer and Christian Rieck and Birgit Vogtenhuber},
	year         = 2026,
	booktitle    = {International Symposium on Graph Drawing and Network Visualization (GD)},
	pages        = {37:1--37:20},
	doi          = {10.4230/LIPIcs.GD.2026.37}
}

@unpublished{aichholzer_2026_slides,
	title        = {Slides and a Bouncy Castle: An Advanced Playground for Reconfiguring Plane Spanning Trees},
	author       = {Oswin Aichholzer and Joseph Dorfer and Anna Hofer and Kai Kobbe and Peter Kramer and Christian Rieck and Birgit Vogtenhuber},
	year         = 2026,
	note         = {Work in progress}
}

@book{cygan_2015_parameterized,
	title        = {Parameterized Algorithms},
	author       = {Marek Cygan and Fedor V. Fomin and {\L}ukasz Kowalik and Daniel Lokshtanov and D{\'a}niel Marx and Marcin Pilipczuk and Micha{\l} Pilipczuk and Saket Saurabh},
	year         = 2015,
	publisher    = {Springer},
	doi          = {10.1007/978-3-319-21275-3}
}

@article{bose_2018_labeled,
	title        = {Flipping Edge-Labelled Triangulations},
	author       = {Prosenjit Bose and Anna Lubiw and Vinayak Pathak and Sander Verdonschot},
	year         = 2018,
	journal      = {Computational Geometry},
	volume       = 68,
	pages        = {309--326},
	doi          = {10.1016/j.comgeo.2017.06.005}
}

@article{lubiw_2019_orbit,
	title        = {A Proof of the Orbit Conjecture for Flipping Edge-Labelled Triangulations},
	author       = {Anna Lubiw and Zuzana Mas{\'a}rov{\'a} and Uli Wagner},
	year         = 2019,
	journal      = {Discrete \& Computational Geometry},
	volume       = 61,
	number       = 4,
	pages        = {880--898},
	doi          = {10.1007/s00454-018-0035-8}
}

    \subparagraph{AI statement.}
    The authors developed all concepts and techniques without artificial intelligence, using it only for minor editing during manuscript preparation.

    \subparagraph{Funding.}
    Joseph Dorfer and Kai Kobbe are supported by the Austrian Science Fund (FWF) \href{https://doi.org/10.55776/DOC183}{10.55776/DOC183}.

    \newpage

\end{document}